\documentclass[11pt,a4paper]{article}
\usepackage[margin=26mm,top=24.5mm,bottom=24.5mm,headheight=14pt,headsep=7mm]{geometry}
\usepackage[T1]{fontenc}
\usepackage{lmodern}
\usepackage{amsmath,amssymb,amsthm,mathtools}
\usepackage[expansion=false]{microtype}
\usepackage{xcolor,fancyhdr,needspace}
\definecolor{navy}{HTML}{164E6B}
\usepackage[pagebackref=true,bookmarksnumbered=true,colorlinks=true,
  linkcolor=navy,citecolor=navy,urlcolor=navy,pdfdisplaydoctitle=true]{hyperref}
\usepackage{bookmark}
\hypersetup{pdftitle={Second-order duality of entanglement-assisted quantum channel coding and simulation},
 pdfauthor={Mario Berta, Hao-Chung Cheng},
 pdfsubject={Quantum information theory},
 pdfkeywords={entanglement-assisted communication, quantum channel simulation, non-signalling assistance, channel dispersion, hypothesis testing}}
\renewcommand*{\backref}[1]{}
\renewcommand*{\backrefalt}[4]{\ifcase #1\or
 {\small [Cited on page~#2.]}\else{\small [Cited on pages~#2.]}\fi}
\newtheorem{theorem}{Theorem}
\newtheorem{lemma}[theorem]{Lemma}
\DeclareMathOperator{\Tr}{Tr}
\DeclareMathOperator{\Var}{Var}
\renewcommand{\Pr}{\operatorname{Pr}}
\DeclareMathOperator{\supp}{supp}
\DeclareMathOperator{\Sym}{Sym}
\newcommand{\N}{\mathcal N}
\newcommand{\K}{\mathcal K}
\newcommand{\E}{\mathbb E}
\newcommand{\EA}{\mathrm{EA}}
\newcommand{\NS}{\mathrm{NS}}
\newcommand{\ket}[1]{\lvert #1\rangle}
\newcommand{\bra}[1]{\langle #1\rvert}
\newcommand{\proj}[1]{\mathbf 1_{\{#1\}}}
\newcommand{\arxiv}[1]{\href{https://arxiv.org/abs/#1}{arXiv:#1}}
\newcommand{\doi}[2]{\href{https://doi.org/#1}{#2}}

\title{Second-order duality of entanglement-assisted\\[2pt]
quantum channel coding and simulation}

\author{{Mario Berta}$^{1}$
 \qquad {Hao-Chung Cheng}$^{2,3,4}$}
\date{}
\makeatletter
\renewcommand{\maketitle}{%
\thispagestyle{plain}
\begin{center}
{\fontsize{16pt}{20pt}\selectfont\bfseries \@title\par}
\vspace{11pt}
{\large\@author\par}
\vspace{6pt}
{\small\itshape
$^{1}$Institute for Quantum Information, RWTH Aachen University, Aachen, Germany\\
$^{2}$Department of Electrical Engineering and Graduate Institute of Communication Engineering,\\
Department of Mathematics, and Center for Quantum Science and Engineering,\\
National Taiwan University, Taipei 10617, Taiwan\\
$^{3}$Physics and Mathematics Divisions, National Center for Theoretical Sciences, Taipei 10617, Taiwan\\
$^{4}$Hon Hai (Foxconn) Quantum Computing Center, New Taipei City 236, Taiwan\par}
\end{center}}
\makeatother

\begin{document}
\maketitle

\begin{abstract}
We derive second-order expansions for the number of classical bits
that a memoryless quantum channel can transmit
and the number needed to simulate it. Both tasks allow shared
entanglement. At fixed decoding error, entangling inputs across channel uses cannot
improve the second-order term. This resolves a conjecture of Datta,
Tomamichel, and Wilde [Quantum Inf. Process. \textbf{15}, 2569 (2016)].
Our converse uses permutation symmetry to reduce the analysis of the
quantum log-likelihood ratio to a Gaussian comparison for sums of
correlated measurement outcomes. A one-shot duality relates coding and
simulation to the same hypothesis testing problem. In particular,
the cost of simulation at purified distance $\epsilon\in(0,1)$ and
the number of bits that can be sent at error probability $1-\epsilon^2$
agree to second order. Both expansions also hold with quantum
non-signalling assistance.
\end{abstract}

\section{Introduction}

\subsection{Motivation}
Suppose Alice and Bob share entanglement. How many classical bits can
Alice send to Bob over $n$ uses of a noisy quantum channel $\N$ while
keeping the decoding error below a given tolerance? Conversely, how
many bits must Alice send over a noiseless classical link to simulate
$n$ uses of $\N$ to a prescribed accuracy?

The entanglement-assisted capacity~\cite{BSST,HS} and the asymptotic
simulation cost per use~\cite{QRST,BCR} both equal the maximum mutual
information $C(\N)$ of the channel. At finite blocklength, the number
of bits Alice can transmit reliably may fall below $nC(\N)$, whereas
the cost of accurate simulation may exceed it. We determine the
coefficient of $\sqrt n$ for each task at fixed error.

Can Alice improve the second-order coding rate by entangling the
inputs to different channel uses? Datta, Tomamichel, and Wilde~\cite[Theorem~3 and
Conjecture~5]{DTW} derived a second-order lower
bound using independent copies of a single input state. They proved
that the bound is tight for covariant channels with an irreducible
input representation and conjectured that it is tight for every
finite-dimensional channel. Khabbazi Oskouei, Mancini, and
Wilde~\cite[Theorem~11]{KMW} extended the lower bound to infinite-dimensional
outputs under an energy constraint and suitable moment assumptions. For unassisted
communication, Song
and Fang~\cite{SF} proved second-order optimality of product inputs
for several classes of channels.

Additivity of the entanglement-assisted capacity fixes the maximum
mutual information at $nC(\N)$ but leaves open how correlations
affect the fluctuations around this mean. Cheng and Berta~\cite{CB}
showed that the Petz--R\'enyi channel information can be strictly
superadditive. At some rates below capacity, correlating the inputs
to just two channel uses can improve the error exponent achieved by
entanglement-assisted random coding.

At fixed error, we show that the gain over independent copies of a
suitably chosen capacity-achieving input is $o(\sqrt n)$ bits.
This resolves the conjecture of Datta, Tomamichel, and Wilde.
To evaluate the Matthews--Wehner bound~\cite{MW} to second order, we
reduce the optimization to symmetric purifications. At a fixed type-I
error we then bound the type-II error from below uniformly over
these purifications.

Ramakrishnan, Tomamichel, and Berta~\cite[Theorems~V.3 and VI.2]{RTB}
studied coding and simulation in the moderate deviations regime.
At fixed error, we show that the two tasks agree to second order
when the allowed decoding error equals the required minimum squared
fidelity of the simulation. This relation follows from a duality
that holds for a single channel use.

Section~\ref{sec:main} states the main results.
Section~\ref{sec:duality} proves the one-shot duality, and
Section~\ref{sec:testing} derives coding bounds from the log-likelihood
ratio. Sections~\ref{sec:blocks} and~\ref{sec:local} prove the converse
for arbitrary inputs using the comparison lemma in Appendix~\ref{app:spectral}.

\subsection{Main results}\label{sec:main}

Let $\N:A\to B$ be a quantum channel. All Hilbert spaces are
finite dimensional. We consider parallel uses of $\N$ and take
logarithms to base two. Write $H(\rho)$ for the von Neumann entropy
of $\rho$ and $\Phi$ for the standard normal distribution function.

Let $\phi_{RA}$ purify the input $\theta_A$, with $R\simeq A$, and set
$\rho_{RB}\coloneqq(\mathrm{id}_R\otimes\N)(\phi_{RA})$.
For $\supp\rho\subseteq\supp\sigma$, the relative entropy $D(\rho\Vert\sigma)$
and its variance $V(\rho\Vert\sigma)$ are the mean and variance of
$\log\rho-\log\sigma$ in $\rho$, with each logarithm extended by zero on
the kernel of its argument. Following Datta, Tomamichel, and Wilde~\cite{DTW}, we define
\begin{equation}\label{eq:IV}
 I(\theta;\N)\coloneqq D(\rho_{RB}\Vert\rho_R\otimes\rho_B),\qquad
 V(\theta;\N)\coloneqq V(\rho_{RB}\Vert\rho_R\otimes\rho_B).
\end{equation}
Both quantities are independent of the purification and continuous in
$\theta$ (Section~\ref{sec:tail}). By compactness, the extrema defining
the entanglement-assisted capacity and dispersion are attained.
\begin{equation}\label{eq:dispersion}
 C(\N)\coloneqq\max_{\theta} I(\theta;\N),\qquad
 V_{\epsilon}(\N)\coloneqq
 \begin{cases}
  \displaystyle\min_{\theta:\,I(\theta;\N)=C(\N)} V(\theta;\N),
       &0<\epsilon<1/2,\\[5pt]
  \displaystyle\max_{\theta:\,I(\theta;\N)=C(\N)} V(\theta;\N),
       &1/2\le\epsilon<1.
 \end{cases}
\end{equation}
We allow shared entanglement ($\EA$) or quantum non-signalling
assistance ($\NS$)~\cite{DW,WXD}. For either form of assistance $a$,
let $M^\star_a(\N,\epsilon)$ be the largest number of equiprobable
classical messages that Alice can send to Bob over $\N$ with average
error probability at most $\epsilon$. The simulation cost
$S^\star_a(\N,\epsilon)$ is the least $\log m$ for which Alice and Bob
can implement a channel $\mathcal M$ satisfying $P(\N,\mathcal M)\le\epsilon$
using assistance $a$ and one noiseless classical message from Alice
to Bob with $m$ possible values.
We use the channel purified distance~\cite[Definition~V.1]{RTB},
\[
 P(\N,\mathcal M)\coloneqq\sup_{\phi_{RA}}P\big((\mathrm{id}_R\otimes\N)(\phi_{RA}),
           (\mathrm{id}_R\otimes\mathcal M)(\phi_{RA})\big),
 \qquad P(\rho,\tau)\coloneqq\sqrt{1-F(\rho,\tau)^2}.
\]
Here $F(\rho,\tau)\coloneqq\|\sqrt\rho\sqrt\tau\|_1$ is the fidelity.
Thus the simulated and ideal outputs must have squared fidelity at
least $1-\epsilon^2$ for every input, including inputs entangled with
a reference. By purification and monotonicity of fidelity, pure
inputs with $R\simeq A$ suffice~\cite{Watrous,FAR}.

We relate both tasks to binary hypothesis testing. A test $0\le T\le I$
has type-I error $\Tr[\rho(I-T)]$ and type-II error $\Tr[\sigma T]$
for the hypotheses $\rho$ and $\sigma$, respectively. The hypothesis testing
relative entropy~\cite{WR} and its channel version~\cite{MW} are
\begin{equation}\label{eq:testing}
 D_{\mathrm{H}}^{\epsilon}(\rho\Vert\sigma)\coloneqq-\log
 \inf_{\substack{0\le T\le I\\\Tr\rho T\ge 1-\epsilon}}\Tr\sigma T,\qquad
 I_{\mathrm{H}}^{\epsilon}(\N)\coloneqq
 \sup_{\theta_A}\inf_{\sigma_B}
 D_{\mathrm{H}}^{\epsilon}(\rho_{RB}\Vert\rho_R\otimes\sigma_B).
\end{equation}

\begin{theorem}[Second-order asymptotics]\label{thm:main}
For $a\in\{\EA,\NS\}$ and fixed $\epsilon\in(0,1)$,
\begin{align}
 \log M^\star_a(\N^{\otimes n},\epsilon)
    &=nC(\N)+\sqrt{nV_{\epsilon}(\N)}\,\Phi^{-1}(\epsilon)+o(\sqrt n),\label{eq:main}\\
 S^\star_a(\N^{\otimes n},\epsilon)
    &=nC(\N)+\sqrt{nV_{1-\epsilon^2}(\N)}\,\Phi^{-1}(1-\epsilon^2)+o(\sqrt n),\label{eq:sim}\\
 I_{\mathrm{H}}^{\epsilon}(\N^{\otimes n})
    &=nC(\N)+\sqrt{nV_{\epsilon}(\N)}\,\Phi^{-1}(\epsilon)+o(\sqrt n).\label{eq:infoexp}
\end{align}
The remainders are uniform on compact subintervals of $(0,1)$.
\end{theorem}
\noindent
For $\epsilon<1/2$, the quantile $\Phi^{-1}(\epsilon)$ is negative.
Among capacity-achieving inputs, the smallest variance therefore
gives the smallest loss in \eqref{eq:main}. For $\epsilon>1/2$ the
sign reverses and the largest variance is optimal. At $\epsilon=1/2$
the second-order term in the coding rate vanishes.

By \eqref{eq:main} and \eqref{eq:sim}, simulation at purified distance
$\epsilon$ and coding at error $1-\epsilon^2$ agree to second order.
The following one-shot bounds explain this relation.

\begin{theorem}[One-shot duality]\label{thm:one}
For $0<\epsilon<1$ and $0<\delta<1-\epsilon^2$,
\begin{align}
 I_{\mathrm{H}}^{1-\epsilon^2-\delta}(\N)-2\log(1/\delta)
 &\le S^\star_{\NS}(\N,\epsilon)\le S^\star_{\EA}(\N,\epsilon)
 \notag\\[-2pt]
 &\le I_{\mathrm{H}}^{1-\epsilon^2}(\N)+\log\frac{1+\epsilon}{1-\epsilon}.
 \label{eq:one}
\end{align}
\end{theorem}
\noindent
Section~\ref{sec:nsbound} shows why the lower bound requires the shift by $\delta$.

To relate \eqref{eq:one} to coding, recall that for $0<\delta<\epsilon<1$,
\begin{equation}\label{eq:order}
 I_{\mathrm{H}}^{\epsilon-\delta}(\N)-\log(1/\delta)
 \le\log M^\star_{\EA}(\N,\epsilon)\le\log M^\star_{\NS}(\N,\epsilon)
 \le I_{\mathrm{H}}^{\epsilon}(\N).
\end{equation}
For each input, Cheng's bound~\cite[Proposition~4]{Cheng} uses
$\sigma_B=\rho_B$ in \eqref{eq:testing}. Taking the infimum over
$\sigma_B$ and then the supremum over inputs gives the first inequality.
The second holds because shared entanglement is non-signalling. The last is
due to Wang, Xie, and Duan~\cite[Proposition~6]{WXD}.

\section{One-shot duality between coding and simulation}\label{sec:duality}

For classical channels, Cao, Ramakrishnan, Berta, and
Tomamichel~\cite[Theorem~5]{CRBT} related the cost of simulation at total
variation distance $\epsilon$ to the number of bits that can be sent
at error $1-\epsilon$. For quantum channels, purified distance at most
$\epsilon$ requires squared fidelity at least $1-\epsilon^2$ for
every input. We will show that this fidelity requirement determines
the decoding error in the one-shot bounds.

The challenge is to construct one protocol that works for every
input. Applying a relation between hypothesis testing and smooth
max-relative entropy~\cite{RLD} to each input state separately would
allow the approximation to depend on that state. Fang, Wang,
Tomamichel, and Berta~\cite{FWTB} optimized over approximating
channels using the diamond distance. Cao, Jain, and
Tomamichel~\cite[Proposition~3]{CJT} used a minimax argument to pass from state
simulation to channel simulation. Oufkir, Fawzi, and Berta~\cite[arXiv version,
Sec.~5]{OFB} converted a non-signalling protocol
into an entanglement-assisted one. We construct Alice's measurement
directly from \eqref{eq:testing} and bound the fidelity of the
resulting channel uniformly over inputs.

\subsection{A lower bound on the communication cost of simulation}\label{sec:nsbound}

In a non-signalling simulation protocol, Alice and Bob share a
bipartite channel. Each party's output marginal is independent of
the other party's input~\cite{DW}. Local operations on shared
entanglement satisfy this condition. Alice sends one classical message to Bob, with
no other communication. Write $J_{\mathcal M}$ for the Choi matrix~\cite{Choi} of
$\mathcal M$, defined using the unnormalized vector
$\sum_i\ket i_R\ket i_A$.

Suppose the message takes $m$ possible values. Let $\mathcal C_{j|k}$
be the completely positive map from $A$ to $B$ corresponding to
Alice's outcome $j$ and Bob's input $k$. Non-signalling from Alice to Bob gives
$\sum_j\mathcal C_{j|k}(X)=(\Tr X)\sigma_k$ for some state $\sigma_k$.
Non-signalling in the other direction makes $\Tr\mathcal C_{j|k}(X)$
independent of $k$. Thus, when Bob sets $k=j$ upon receiving $j$,
the resulting map $\mathcal M\coloneqq\sum_j\mathcal C_{j|j}$ is
trace preserving. As in the proof of Duan and Winter's
theorem~\cite[Sec.~III.B]{DW}, positivity of the Choi matrices gives
\[
 J_{\mathcal M}\le \sum_{j,k} J_{\mathcal C_{j|k}}
   =m I_R\otimes\sigma_B,\qquad \sigma_B\coloneqq\frac1m\sum_k \sigma_k .
\]

Conversely, Duan and Winter~\cite[Theorem~2]{DW} showed that $m$
messages suffice to simulate
$\mathcal M$ exactly whenever $J_{\mathcal M}\le m I_R\otimes\sigma_B$
for some state $\sigma_B$.

Suppose $P(\N,\mathcal M)\le\epsilon$. Fix a purified input and
let $a$ and $b$ be the probabilities that a test $T_{RB}$ accepts
the outputs of $\N$ and $\mathcal M$, respectively. By monotonicity
of fidelity under measurement~\cite{Watrous,FAR},
$\sqrt{ab}+\sqrt{(1-a)(1-b)}\ge\sqrt{1-\epsilon^2}$.
If $a\ge\epsilon^2+\delta$, then
\begin{align*}
 \delta&\le a-\epsilon^2\le
   \big(\sqrt{ab}+\sqrt{(1-a)(1-b)}\big)^2-(1-a)\\
 &= (2a-1)b+2\sqrt{a(1-a)b(1-b)}\le\sqrt b.
\end{align*}
The last inequality follows from Cauchy--Schwarz and
$(2a-1)^2+4a(1-a)=1$. The Choi inequality says that
$X\mapsto m(\Tr X)\sigma_B-\mathcal M(X)$ is completely positive.
Thus the simulated state on $RB$ is bounded above by
$m\rho_R\otimes\sigma_B$.
Hence $m\Tr[(\rho_R\otimes\sigma_B)T_{RB}]\ge b\ge\delta^2$.
This holds for every input with the same $\sigma_B$. Taking negative
logarithms and applying \eqref{eq:testing} proves the lower bound
in \eqref{eq:one}.

\paragraph{Example (erasure channel).}
Fix $\epsilon\in(0,1)$. Let $\N$ transmit its $d$-dimensional input
with probability $\epsilon^2$ and otherwise return an orthogonal
erasure flag. Always returning the flag simulates one use at purified
distance $\epsilon$ without communication. Dense coding~\cite{BW,Werner}
allows Bob to distinguish $d^2$ messages whenever transmission succeeds.
Hence, by \eqref{eq:order},
\[
 S^\star_{\EA}(\N,\epsilon)=0,\qquad
 I_{\mathrm{H}}^{1-\epsilon^2}(\N)
 \ge \log M^\star_{\EA}(\N,1-\epsilon^2)\ge 2\log d .
\]
Thus no additive constant independent of $d$ can replace the shift
by $\delta$ in the lower bound of \eqref{eq:one}.

For $n$ uses, always returning erasure flags gives purified distance
$\sqrt{1-(1-\epsilon^2)^n}\to1$. Since $I(\theta;\N)=2\epsilon^2H(\theta)$~\cite{BSST},
the maximally mixed input uniquely achieves capacity. Its log-likelihood
ratio is $2\log d$ on transmission and zero on erasure. Theorem~\ref{thm:main}
therefore gives
\[
 S^\star_{\EA}(\N^{\otimes n},\epsilon)
 =2n\epsilon^2\log d+
 2\sqrt{n\epsilon^2(1-\epsilon^2)}\,\Phi^{-1}(1-\epsilon^2)\log d+o(\sqrt n),
\]
which agrees with $\log M^\star_{\EA}(\N^{\otimes n},1-\epsilon^2)$ to second order.

\subsection{Approximating the channel isometry by a contraction}\label{sec:overlap}

To construct the protocol, we first express \eqref{eq:testing} in terms
of the Choi matrix~\cite[arXiv version, Proposition~24]{MW}. The
minimum below is over states $\rho_R$ and operators $F_{RB}$.
\begin{equation}\label{eq:primal}
 2^{-I_{\mathrm{H}}^\epsilon(\N)}
 =\min\big\{\|\Tr_R F_{RB}\|_\infty:
 0\le F_{RB}\le\rho_R\otimes I_B,\ \Tr J_\N F_{RB}\ge1-\epsilon\big\}.
\end{equation}
For a fixed input, the type-II error is bilinear in the test and
$\sigma_B$, and both feasible sets are compact and convex. Sion's
minimax theorem~\cite{Sion} therefore interchanges the maximum over
$\sigma_B$ and the minimum over tests. Use the purification
$(I_R\otimes\sqrt{\theta_A})\sum_i\ket i_R\ket i_A$.
Then $\rho_R=\theta_A^{\mathsf T}$ and
$\rho_{RB}=\sqrt{\rho_R}\,J_\N\sqrt{\rho_R}$, with identities on $B$
understood. The substitution
$F_{RB}\coloneqq\sqrt{\rho_R}\,T_{RB}\sqrt{\rho_R}$ is reversible
on the support of $\rho_R$. The acceptance probability becomes
$\Tr J_\N F_{RB}$ and the worst type-II error is
$\sup_{\sigma_B}\Tr[\sigma_B\Tr_R F_{RB}]=\|\Tr_R F_{RB}\|_\infty$.
The feasible pairs in \eqref{eq:primal} form a compact set, so the
minimum is attained.

Apply \eqref{eq:primal} at type-I error $1-\epsilon^2$ and set
$\beta\coloneqq 2^{-I_{\mathrm{H}}^{1-\epsilon^2}(\N)}$. Then $\beta>0$,
since $\Tr_R F_{RB}=0$ would force $F_{RB}=0$. Conversely, maximize
$\Tr J_\N F_{RB}$ over $\rho_R$ and $0\le F_{RB}\le\rho_R\otimes I_B$
subject to $\Tr_R F_{RB}\le\beta I_B$. The maximum is exactly
$\epsilon^2$. An optimizer of \eqref{eq:primal} achieves at least this
value, and any larger value would allow us to scale down $F_{RB}$
and decrease $\beta$. The dual of this maximization is
\begin{equation}\label{eq:dual}
 \epsilon^2=\min\big\{\|\Tr_B Q\|_\infty+\beta\Tr Y:
              Q,Y\ge0,\ J_\N\le Q+I_R\otimes Y\big\}.
\end{equation}
The dual variables $Q$ and $Y$ correspond to the constraints
$F_{RB}\le\rho_R\otimes I_B$ and $\Tr_R F_{RB}\le\beta I_B$.
Maximizing over $F_{RB}\ge0$ requires $J_\N\le Q+I_R\otimes Y$.
Maximizing $\Tr[\rho_R(\Tr_B Q)]$ over $\rho_R$ gives the operator
norm in \eqref{eq:dual}. Taking $\rho_R$ maximally mixed and $F_{RB}$
a sufficiently small positive multiple of $I$ gives strict feasibility.
Thus strong duality holds and the minimum is attained~\cite[Theorem~1.18]{Watrous}.
For a minimizing pair, put
$\mu\coloneqq\|\Tr_B Q\|_\infty$. Then $\mu+\beta\Tr Y=\epsilon^2$.
In fact $\mu<\epsilon^2$, since $Y=0$ would imply $Q\ge J_\N$ and
$\mu\ge1$.

To see how the dual variables determine the protocol, we split
the channel isometry into a part controlled by $Y$ and a remainder
of norm at most $\sqrt\mu$.

Let $U:A\to B\otimes E$ be an isometry with
$\N(\theta)=\Tr_E U\theta U^\dagger$~\cite{Stinespring}.
For $X:A\to B\otimes E$, write
$\ket X\coloneqq\sum_i\ket i_R X\ket i_A$ and
$J_X\coloneqq\Tr_E\ket X\bra X$. Since $J_U=J_\N\le Q+I_R\otimes Y$,
$\ket U$ lies in the support of $(Q+I_R\otimes Y)\otimes I_E$.
For positive operators we take inverses on the support and extend
them by zero on the kernel. Suppressing the identity on $E$, write
\[
 \ket W\coloneqq(I_R\otimes Y)(Q+I_R\otimes Y)^{-1}\ket U,\qquad
 \ket{U-W}=Q(Q+I_R\otimes Y)^{-1}\ket U .
\]
For each summand $D$ of $Q+I_R\otimes Y$, conjugating
$J_\N\le Q+I_R\otimes Y$ by $D(Q+I_R\otimes Y)^{-1}$ bounds the
corresponding Choi matrix by $D(Q+I_R\otimes Y)^{-1}D\le D$.
The last inequality holds because $(Q+I_R\otimes Y)^{-1/2}D^{1/2}$
is a contraction. Thus
\[
 J_W\le I_R\otimes Y,\qquad J_{U-W}\le Q,\qquad \|U-W\|_\infty\le\sqrt\mu .
\]
The norm bound follows from $\Tr_B J_X=(X^\dagger X)^{\mathsf T}$.

The same overlap with $U$ on every input will make the error
vectors for distinct messages orthogonal. Since
$\|I-U^\dagger W\|_\infty\le\sqrt\mu<1$, we can correct $W$ on the input
space by setting
\[
 c\coloneqq\sqrt{1-\mu},\qquad \widetilde{U}\coloneqq cW(U^\dagger W)^{-1}.
\]
Then $U^\dagger \widetilde{U}=cI$, and $\widetilde{U}$ is a contraction. Indeed,
expanding $(U-W)^\dagger(U-W)\le\mu I$ and completing the square gives
\[
 W^\dagger W\le U^\dagger W+W^\dagger U-c^2I
 \le c^{-2}W^\dagger UU^\dagger W .
\]
Consequently
\begin{equation}
 c^2 I\le \widetilde{U}^\dagger \widetilde{U}\le I,\qquad
 J_{\widetilde{U}}\le \frac{1+\sqrt\mu}{1-\sqrt\mu}\,I_R\otimes Y .
 \label{eq:overlap}
\end{equation}
The lower bound uses $\widetilde{U}^\dagger UU^\dagger \widetilde{U}=c^2I$. For the bound
on $J_{\widetilde{U}}$, conjugate $J_W\le I_R\otimes Y$ on $R$ by
$c[(U^\dagger W)^{-1}]^{\mathsf T}$, whose squared norm is at most
$c^2/(1-\sqrt\mu)^2$.

\subsection{An explicit entanglement-assisted simulation protocol}\label{sec:protocol}

Alice and Bob share one entangled pair for each possible message~\cite[arXiv
version, Sec.~5.1]{OFB}. Alice measures the input together
with her halves of the pairs. Her outcome tells Bob which of his
systems to return. We now construct her measurement from $\widetilde{U}$.

\begin{lemma}[Communication cost and simulation error]\label{lem:ports}
Let $U:A\to B\otimes E$ be a Stinespring isometry of $\N$.
Suppose a contraction $\widetilde{U}:A\to B\otimes E$ satisfies
\[
 U^\dagger \widetilde{U}=cI,\qquad J_{\widetilde{U}}\le I_R\otimes Z
\]
for some $Z\ge0$ and $0<c\le1$. For every positive integer $m$,
there is an entanglement-assisted protocol with $m$ possible
classical messages that implements a channel $\mathcal M$ satisfying
\begin{equation}
 P(\N,\mathcal M)^2\le 1-c^2+\frac{\Tr Z-c^2}{m}.
 \label{eq:ports}
\end{equation}
\end{lemma}

\begin{proof}
Alice and Bob share $m$ copies of
$\ket{\sigma}_{B'B}\coloneqq\sum_b\sqrt{\sigma_b}\ket b_{B'}\ket b_B$,
where $\sigma_B\coloneqq Z/\Tr Z$ has eigenvalues $\sigma_b$ and
eigenvectors $\ket b$. Here $\Tr Z\ge c^2>0$ follows by tracing
$J_{\widetilde{U}}\le I_R\otimes Z$ and using $\widetilde{U}^\dagger \widetilde{U}\ge c^2 I$. Alice holds the $B'$ systems. We represent
$\widetilde{U}$ by a linear map $D:A\otimes B'\to E$ such that, up to
the order of tensor factors,
\[
 (D\otimes I_B)(\ket a_A\ket\sigma_{B'B})=\widetilde{U}\ket a_A,\qquad
 D^\dagger D\le(\Tr Z) I .
\]
For $\sigma_b>0$, set
$D(\ket a\ket b)\coloneqq\sigma_b^{-1/2}(\bra b_B\otimes I_E)\widetilde{U}\ket a$,
and set it to zero otherwise. The bound on $J_{\widetilde{U}}$ implies that the range
of $\widetilde{U}$ lies in $\supp\sigma_B\otimes E$. It also gives the norm
bound, since in the chosen product bases
\[
 D^\dagger D
 =\big[(I_R\otimes\sigma_B^{-1/2})J_{\widetilde{U}}
       (I_R\otimes\sigma_B^{-1/2})\big]^{\mathsf T}
 \le (\Tr Z)I .
\]

Let $D_i$ act as $D$ on $AB'_i$ and as the identity on Alice's
other registers. List the remaining $B'_j$ registers in order of
increasing $j$ so that all $D_i$ have the same output space. Set
\[
 T\coloneqq\frac1{\sqrt m}\sum_{i=1}^m\ket i\otimes D_i,\qquad
 K\coloneqq 2T(I+T^\dagger T)^{-1}.
\]
The map $T$ need not be a contraction. In $K$, each singular
value $s$ of $T$ becomes $2s/(1+s^2)\le1$. Alice can therefore use
$K$ as the success operator and $I-K^\dagger K$ as the failure
effect. On success, she measures the message register in the basis
$\{\ket i\}$ and sends the outcome $i$. On failure, she sends $1$.
Bob returns the indicated system.

Fix a pure input $\ket\phi_{RA}$ and set
$x\coloneqq\ket\phi\ket\sigma^{\otimes m}$. We suppress identities
on $R$ and Bob's registers. Let $w_i$ be the vector obtained by
applying $U$ to $A$ with output
$B_iE$ and adjoining the other $m-1$ entangled pairs. Set
$w\coloneqq m^{-1/2}\sum_i\ket i\otimes w_i$. Measuring the first
register of $w$ and returning the indicated system implements $\N$
on this input. Since $\widetilde{U}$ is a contraction and $U^\dagger \widetilde{U}=cI$,
\[
 \|Tx\|\le1,\qquad \langle w,Tx\rangle=c,\qquad
 \|T^\dagger w\|^2\le c^2+\frac{\Tr Z-c^2}{m}.
\]
To see the factor $1/m$ in the last bound, write $T^\dagger w$
as the average of the vectors $D_i^\dagger w_i$. By
$\widetilde{U}^\dagger U=cI$, projecting each of these vectors onto $\ket\sigma$
on pair $i$ gives the same vector $cx$. The difference
$D_i^\dagger w_i-cx$ is orthogonal to $\ket\sigma$ on pair $i$
and has $\ket\sigma$ on every other pair. These differences are
mutually orthogonal, each with squared norm at most $\Tr Z-c^2$
since $\|D_i\|_\infty^2\le\Tr Z$.
Their average therefore has squared norm at most $(\Tr Z-c^2)/m$.

Before measurement, the actual and ideal states are represented by
the unit vectors
\[
     Kx\oplus\sqrt{I-K^\dagger K}\,x
     \qquad\text{and}\qquad w\oplus 0 ,
\]
where the summands record success and failure. Apply the same
channel to both states. It reads the outcome, returns the indicated
system (or $B_1$ on failure), and discards the other registers
apart from $R$.
By monotonicity of fidelity~\cite[Theorem~3.27]{Watrous}, the
fidelity $F$ between the resulting states on $RB$ satisfies
\[
 F\ge\operatorname{Re}\langle w,Kx\rangle
 \ge 2c-\|T^\dagger w\|\,\|Tx\|
 \ge 2c-\sqrt{c^2+(\Tr Z-c^2)/m},
\]
where we used $K=2T-TK^\dagger T$ and
$|\langle T^\dagger w,K^\dagger Tx\rangle|\le\|T^\dagger w\|\,\|Tx\|$. Moving the square root to the left and using
$(a+b)^2\le2(a^2+b^2)$ gives $F^2\ge c^2-(\Tr Z-c^2)/m$.
As the protocol is independent of the input, this proves \eqref{eq:ports}.
\end{proof}

\subsection{From the one-shot bounds to the second-order formulas}\label{sec:transfer}

\begin{proof}[Completion of the proof of Theorem~\ref{thm:one}]
By \eqref{eq:overlap}, the contraction $\widetilde{U}$ from Section~\ref{sec:overlap}
satisfies the hypotheses of Lemma~\ref{lem:ports} with
\[
 Z\coloneqq\frac{1+\sqrt\mu}{1-\sqrt\mu}Y,\qquad
 m\coloneqq\left\lfloor\frac{1+\epsilon}{1-\epsilon}\,
       2^{I_{\mathrm{H}}^{1-\epsilon^2}(\N)}\right\rfloor .
\]
The test $\epsilon^2 I$ gives $\beta\le\epsilon^2$, so $m\ge1$.
Since $\beta\Tr Y=\epsilon^2-\mu$ and $\sqrt\mu<\epsilon$,
\[
 \Tr Z=\frac{1+\sqrt\mu}{1-\sqrt\mu}\,
          \frac{\epsilon^2-\mu}{\beta}
 \le (m+1)(\epsilon^2-\mu).
\]
Substituting $c^2=1-\mu$ into \eqref{eq:ports} now gives
\begin{equation}
 P(\N,\mathcal M)^2
 \le\mu+\frac{\Tr Z-(1-\mu)}{m}
 \le\epsilon^2-\frac{1-\epsilon^2}{m}.
 \label{eq:margin}
\end{equation}
The term $-c^2/m$ in \eqref{eq:ports} allows us to round $m$ down.
This proves the upper bound in \eqref{eq:one}.
\end{proof}

\paragraph{Simulation with non-signalling assistance.}
Minimize $\Tr Z$ over $Z\ge0$ and channels
$\mathcal M$ with $P(\N,\mathcal M)\le\epsilon$ and
$J_{\mathcal M}\le I_R\otimes Z$. By the characterization in Section~\ref{sec:nsbound},
$S^\star_{\NS}(\N,\epsilon)=\log\lceil\min\Tr Z\rceil$.
The logarithm of the unrounded minimum is the purified-distance
analogue of the smooth channel max-information in~\cite{FWTB}.
It still satisfies the lower bound in \eqref{eq:one} because the
argument in Section~\ref{sec:nsbound} applies with $m=\Tr Z$.

For an upper bound, use the isometry $\widetilde{U}(\widetilde{U}^\dagger \widetilde{U})^{-1/2}$
obtained from the contraction in Section~\ref{sec:overlap}. Since
$U^\dagger \widetilde{U}(\widetilde{U}^\dagger \widetilde{U})^{-1/2}=c(\widetilde{U}^\dagger \widetilde{U})^{-1/2}\ge cI$,
the squared overlap is at least $c^2=1-\mu$ for every input.
Its channel $\mathcal M$ therefore satisfies
$P(\N,\mathcal M)\le\sqrt\mu$. By \eqref{eq:overlap} and
$\|(\widetilde{U}^\dagger \widetilde{U})^{-1/2}\|_\infty\le1/c$,
$J_{\mathcal M}\le I_R\otimes Y/(1-\sqrt\mu)^2$. Consequently,
\[
 \min\Tr Z\le\frac{\Tr Y}{(1-\sqrt\mu)^2}
 =\frac{\epsilon^2-\mu}{\beta(1-\sqrt\mu)^2}
 \le\frac{\epsilon^2}{\beta(1-\epsilon^2)} ,
\]
where the last step is equivalent to $(\sqrt\mu-\epsilon^2)^2\ge0$.

\paragraph{Why a fixed-error expansion suffices.}
Suppose \eqref{eq:infoexp} holds for each fixed $\epsilon\in(0,1)$.
After subtracting $nC(\N)$ and dividing by $\sqrt n$, the left side
is nondecreasing in $\epsilon$. Its limit
$\sqrt{V_{\epsilon}(\N)}\,\Phi^{-1}(\epsilon)$ is continuous even at
$1/2$, where $\Phi^{-1}$ vanishes. Convergence is therefore uniform
on every compact subinterval of $(0,1)$. Indeed, choose a finite
partition so that the limit varies by at most a prescribed amount
between consecutive points. Monotonicity bounds the error by this
amount plus the largest error at a partition point.

Applying uniform convergence on a slightly larger compact subinterval
and using uniform continuity of the limit, we obtain
\[
 I_{\mathrm{H}}^{\epsilon-1/n}(\N^{\otimes n})
 =I_{\mathrm{H}}^\epsilon(\N^{\otimes n})+o(\sqrt n).
\]
The same holds with $\epsilon$ replaced by $1-\epsilon^2$.
For sufficiently large $n$, taking $\delta=1/n$ in \eqref{eq:order}
and \eqref{eq:one} incurs only $O(\log n)$ in the explicit additive
terms. This proves \eqref{eq:main} and \eqref{eq:sim} with the stated uniformity.

\section{Coding bounds from the log-likelihood ratio}\label{sec:testing}

One input suffices to prove a lower bound on the number of messages.
An upper bound on $I_{\mathrm{H}}^{\epsilon}(\N^{\otimes n})$ must
cover every input. We express both bounds in terms of the probability
that a log-likelihood ratio falls below a threshold.

\subsection{Symmetric purifications}

Fix a Stinespring isometry $U:A\to B\otimes E$ for $\N$~\cite{Stinespring}.
For each purification $\ket\phi_{RA}$ of an input $\theta_A$, write
\begin{equation}\label{eq:pure}
  \ket{\psi}_{RBE}\coloneqq(I_R\otimes U)\ket{\phi}_{RA},\qquad
  \psi_{RB}\coloneqq(\mathrm{id}_R\otimes\N)(\phi_{RA}).
\end{equation}
We use $\psi$ for the pure state $\ket\psi\bra\psi$.
As $\ket\phi$ varies, $\ket\psi$ ranges over the unit sphere of
$\K\coloneqq(I_R\otimes U)(R\otimes A)$, a subspace of dimension
$(\dim A)^2$.

In \eqref{eq:primal} for $\N^{\otimes n}$, average $\rho_{R^n}$ and
$F_{R^nB^n}$ over simultaneous permutations of the $n$ copies.
Since $J_{\N^{\otimes n}}=J_\N^{\otimes n}$, averaging preserves
the acceptance probability. Convexity of the operator norm ensures
that the worst type-II error cannot increase. Since permutation
matrices are real, the transpose of the averaged reference state is
also permutation invariant. Thus a permutation-invariant input
suffices~\cite[Sec.~V.E]{MW}.

The canonical purification of an invariant input,
\[
  (I_{R^n}\otimes\sqrt{\theta_{A^n}})
  \sum_{a^n}\ket{a^n}_{R^n}\ket{a^n}_{A^n},
\]
is invariant under simultaneous permutations of the reference and
input systems. Applying $U^{\otimes n}$ gives a unit vector in
$\Sym^n\K$, the symmetric subspace of $\K^{\otimes n}$.
Choosing $\sigma_{B^n}=\psi_{B^n}$ in the infimum in
\eqref{eq:testing} gives
\begin{equation}\label{eq:symmetric}
 I_{\mathrm{H}}^{\epsilon}(\N^{\otimes n})
 \le \sup_{\substack{\ket\psi\in\Sym^n\K\\ \|\psi\|=1}}
 D_{\mathrm{H}}^{\epsilon}(\psi_{R^nB^n}\Vert\psi_{R^n}\otimes\psi_{B^n}).
\end{equation}
Conversely, every vector in \eqref{eq:symmetric} comes from a pure
input to $I_{R^n}\otimes U^{\otimes n}$. We can use any such input
to construct an entanglement-assisted code~\cite[Proposition~4]{Cheng}.

\subsection{Measuring the log-likelihood ratio on a purification}

For this calculation, write $R,B,E$ for $R^n,B^n,E^n$, respectively.
Take a Schmidt decomposition across $RB:E$ and diagonalize the
marginals on $R$ and $B$,
\[
 \ket\psi_{RBE}=\sum_i\sqrt{\lambda_i}\ket{u_i}_{RB}\ket{e_i}_E,
 \qquad \psi_R=\sum_j p_j\ket{r_j}\bra{r_j},\qquad
 \psi_B=\sum_\ell q_\ell\ket{b_\ell}\bra{b_\ell}.
\]
The hypotheses $\psi_{RB}$ and $\psi_R\otimes\psi_B$ need not
commute, so in general we cannot measure both in a common eigenbasis
on $RB$. The Schmidt decomposition gives another way to obtain the
three indices. Measure $E$ in a basis extending the Schmidt vectors
$\ket{e_i}$ and measure $R$ and $B$ in their marginal eigenbases.
For each nonzero Schmidt coefficient, the joint probability is
\begin{equation}\label{eq:nsz}
 |\langle r_j,b_\ell,e_i|\psi\rangle|^2
 =\lambda_i\,|\langle r_j,b_\ell|u_i\rangle|^2.
\end{equation}

Complete $\{\ket{u_i}\}$ to an eigenbasis of $\psi_{RB}$ by
assigning eigenvalue zero to each added vector. The right side of
\eqref{eq:nsz} then assigns zero mass to the added indices. Replacing
$\lambda_i$ by $p_jq_\ell$ gives a second probability distribution.
These are the Nussbaum--Szko\l a distributions~\cite{NSz}.
On the support of the first, $p_jq_\ell>0$ and the squared overlap
cancels in the likelihood ratio. Thus
\begin{equation}\label{eq:schmidt}
 \log\frac{\lambda_i}{p_jq_\ell}
   =\log\lambda_i-\log p_j-\log q_\ell .
\end{equation}
Thus the three logarithms can be measured on different systems of
the purification.

\subsection{The probability of falling below the coding threshold}\label{sec:tail}

We distinguish the state $\rho_{RBE}$ defining the observable from
the state $\tau_{RBE}$ on which we measure it. Let
\begin{equation}\label{eq:L}
 L_\rho\coloneqq\log\rho_E-\log\rho_R-\log\rho_B,\qquad
 \Pr_\tau\{L_\rho\le t\}\coloneqq\Tr\!\left[\tau\proj{L_\rho\le t}\right].
\end{equation}
Each logarithm acts on the indicated system. We take all spectral
projections of $L_\rho$ on the product of the marginal supports,
which contains $\supp\tau$ in every application. We write $\E_\tau$
for expectation in $\tau$. If $p_R,p_B,p_E$ are the measured marginal
eigenvalues of $\rho$, then $L_\rho\le t$ means $p_E\le 2^t p_Rp_B$.

For a pure state $\psi$, \eqref{eq:nsz} and \eqref{eq:schmidt} give
\begin{equation}\label{eq:pur}
 \Pr_\psi\{L_\psi\le t\}
  =\sum_{i,j,\ell:\,\lambda_i\le 2^t p_jq_\ell}
               \lambda_i\,|\langle r_j,b_\ell|u_i\rangle|^2.
\end{equation}
The first two moments of $L_\psi$ in $\psi$ agree with those of
$\log\psi_{RB}-\log(\psi_R\otimes\psi_B)$ in $\psi_{RB}$~\cite{Li,AJ}.
Indeed, in the second moment the two cross terms have equal traces
because $\psi_{RB}$ commutes with $\log\psi_{RB}$. For one channel
use the mean and variance are $I(\theta;\N)$ and $V(\theta;\N)$.

\paragraph{Continuity of the moments.}
For fixed $R,B,E$, the first four moments of $L_\rho$ in $\rho$
are continuous in $\rho$, even at singular states. To see this,
replace each $\log x$ by $\log\max\{x,\delta\}$ for $0<\delta<1$.
The resulting moments are continuous by functional calculus.
In the marginal eigenbases, each joint outcome of probability $p>0$
under $\rho$ satisfies $p\le\min\{p_R,p_B,p_E\}$. Only terms with
$p<\delta$ can change. For $1\le k\le4$, each such term in the
$k$th moment is bounded in absolute value by $p(3|\log p|)^k$
both before and after the replacement. This bound tends to zero as
$p\downarrow0$. Since the number of outcomes is fixed, the modified
moments converge uniformly in $\rho$ as $\delta\downarrow0$.
Compactness gives a uniform fourth moment bound. Since the canonical
purification varies continuously with the input, both quantities in
\eqref{eq:IV} are continuous as well.

\begin{theorem}[Asymptotic lower tail over symmetric purifications]\label{thm:tail}
For every $r\ne0$,
\begin{equation}\label{eq:tail}
 \lim_{n\to\infty}\inf_{\substack{\ket\psi\in\Sym^n\K\\\|\psi\|=1}}
 \Pr_\psi\{L_\psi\le nC(\N)+\sqrt n\,r\}
 =\min_{\theta:\,I(\theta;\N)=C(\N)}
   \Phi\!\left(\frac{r}{\sqrt{V(\theta;\N)}}\right).
\end{equation}
Here and below, when $V(\theta;\N)=0$, we interpret
$\Phi(r/\sqrt{V(\theta;\N)})$ as $\mathbf 1_{\{r>0\}}$ for $r\ne0$.
\end{theorem}

If every capacity-achieving input has positive variance, compactness
gives a positive minimum variance. Monotonicity in $r$ then gives
the limit $1/2$ at $r=0$. The coding bounds require only $r\ne0$.

\paragraph{Product inputs.}
Fix a capacity-achieving input $\theta$ and the corresponding vector
$\ket\psi$ in \eqref{eq:pure}. For $n$ independent copies, the
eigenvalues of each marginal are products of the corresponding
single-copy eigenvalues. By \eqref{eq:schmidt}, the log-likelihood
ratio is the sum of independent observations $L_\psi^{(i)}$ of
$L_\psi$, each with mean $C(\N)$ and variance $V(\theta;\N)$. Thus
\begin{align*}
 \Pr_{\psi^{\otimes n}}\{L_{\psi^{\otimes n}}\le nC(\N)+\sqrt n\,r\}
 &=\Pr\!\left\{\frac1{\sqrt n}\sum_{i=1}^n
                   \big(L_\psi^{(i)}-C(\N)\big)\le r\right\}\\
 &\longrightarrow\Phi\!\left(\frac r{\sqrt{V(\theta;\N)}}\right).
\end{align*}
For positive variance the limit follows from the central limit theorem.
For zero variance every outcome equals $C(\N)$ almost surely.
Minimizing over capacity-achieving inputs proves the upper bound
in \eqref{eq:tail}. The lower bound must hold for every sequence
of symmetric purifications, including those entangled across uses.

\subsection{From tail probabilities to coding bounds}\label{sec:testingbounds}

We adapt Li's construction~\cite[Sec.~3.2]{Li} by grouping the
eigenvalues of the alternative state into dyadic intervals.
Appendix~\ref{app:spectral} uses this construction to
compare the upper tails of $L_\rho$ and $L_\sigma$ in a fixed state.

\begin{lemma}\label{lem:projection}
Let $\{\ket{u_i}\}$ and $\{\ket{v_j}\}$ be orthonormal eigenbases of
states $\rho$ and $\sigma$ on the same space, with eigenvalues $a_i$
and $b_j$, respectively. We include zero eigenvalues. For every real $u$ there
is an orthogonal projection $W$ such that
\begin{equation}\label{eq:zero}
 \Tr\sigma W\le 4\,2^{-u},\qquad
 \bra{v_j}(I-W)\ket{u_i}=0\quad\text{if }a_i>2^u b_j .
\end{equation}
\end{lemma}

\Needspace{11\baselineskip}
\begin{proof}
In a common eigenbasis we could simply accept whenever
$a_i>2^u b_i$. For general states, we group the positive eigenvalues
of $\sigma$ into intervals whose endpoints differ by a factor of two.
Within each interval we can use a common threshold for the
eigenvalues of $\rho$. Let
\[
 \Pi_k\coloneqq\proj{2^{-k-1}I<\sigma\le2^{-k}I},\qquad k=0,1,\ldots .
\]
If $b_j$ lies in interval $k$ and $a_i>2^u b_j$, then
$a_i>2^{u-k-1}$. To make the matrix element in \eqref{eq:zero} vanish,
we include $\Pi_k\ket{u_i}$ in the range of $W$. More precisely, let
$W$ project onto the orthogonal sum of $\ker\sigma$ and the
subspaces
\[
   \operatorname{span}\{\Pi_k\ket{u_i}:a_i>2^{u-k-1}\},
                         \qquad k=0,1,\ldots .
\]
Since $W$ commutes with $\Pi_k$, we have
$\bra{v_j}(I-W)\ket{u_i}=\bra{v_j}(I-W)\Pi_k\ket{u_i}=0$ for the
indices above. If $b_j=0$, then $W\ket{v_j}=\ket{v_j}$.

For each $k$, the dimension of this subspace is at most the number
of indices $i$ with $a_i>2^{u-k-1}$. The compression of $\sigma$ to the
subspace is bounded above by $2^{-k}I$. Hence
\[
 \Tr\sigma W
 \le\sum_{k\ge0}2^{-k}\#\{i:a_i>2^{u-k-1}\}
 =\sum_i\sum_{k:\,2^{-k}<2^{1-u}a_i}2^{-k}
 \le 4\,2^{-u}\sum_i a_i .
\]
The final bound follows by summing the geometric series for each $i$.
\end{proof}

Let $\ket\psi$ range over the unit vectors in $\Sym^n\K$.
For achievability, one input with a sufficiently small lower tail
suffices. For the converse, the lower tail must be large for every
such input. More precisely, for $0<\delta<\min\{\epsilon,1-\epsilon\}$,
\begin{align}
 \Pr_\psi\{L_\psi\le t\}<\epsilon-\delta\ \text{for some }\psi
 &\ \Longrightarrow\
 \log M^\star_{\EA}(\N^{\otimes n},\epsilon)\ge t-2-\log(1/\delta),
 \label{eq:ach}\\
 \Pr_\psi\{L_\psi\le t\}>\epsilon+\delta\ \text{for every }\psi
 &\ \Longrightarrow\
 I_{\mathrm{H}}^{\epsilon}(\N^{\otimes n})\le t+2\log(2/\delta).
 \label{eq:conv}
\end{align}

\paragraph{Achievability.}
Fix $\psi$ as in \eqref{eq:ach}. Apply Lemma~\ref{lem:projection}
with $u=t$ to the hypotheses in \eqref{eq:symmetric}. Whenever
$\lambda_i>0$, \eqref{eq:zero} places $(I-W)\ket{u_i}$ in the
span of the vectors $\ket{r_j,b_\ell}$ with
$\lambda_i\le 2^t p_jq_\ell$. Taking the inner product with $\ket{u_i}$
and applying Cauchy--Schwarz on this subspace gives
\[
 \|(I-W)\ket{u_i}\|^2
 =\langle u_i|(I-W)|u_i\rangle
 \le\sum_{j,\ell:\,\lambda_i\le 2^t p_jq_\ell}
               |\langle r_j,b_\ell|u_i\rangle|^2 .
\]
Multiplying by $\lambda_i$ and summing over $i$ bounds the type-I
error by \eqref{eq:pur}, which is below $\epsilon-\delta$.
The type-II error is at most $4\,2^{-t}$. Hence
$D_{\mathrm{H}}^{\epsilon-\delta}(\psi_{R^nB^n}\Vert\psi_{R^n}\otimes\psi_{B^n})\ge t-2$.
Cheng's bound~\cite[Proposition~4]{Cheng} now gives \eqref{eq:ach}.

\paragraph{Converse.}
Fix $\psi$ and a test $T$ on $R^nB^n$ with type-I error at most $\epsilon$.
Insert $I=(I-T)+T$ into each inner product in \eqref{eq:pur}~\cite{LVK,CL}. The
square root of the resulting sum is the Euclidean
norm of a vector of amplitudes. Apply the triangle inequality, then
use $\lambda_i\le 2^t p_jq_\ell$ in the term containing $T$.
Extending both sums of squares to all triples and using completeness
of the eigenbases gives
\[
 \sqrt{\Pr_\psi\{L_\psi\le t\}}
 \le \sqrt{\Tr\psi_{R^nB^n}(I-T)^2}
   +\sqrt{2^t\Tr[(\psi_{R^n}\otimes\psi_{B^n})T^2]} .
\]
By the premise of \eqref{eq:conv}, the left side exceeds
$\sqrt{\epsilon+\delta}\ge\sqrt\epsilon+\delta/2$. Since
$(I-T)^2\le I-T$, the first term is at most $\sqrt\epsilon$.
The second term must therefore exceed $\delta/2$. Using $T^2\le T$
gives a type-II error of at least $2^{-t}\delta^2/4$.
Taking negative logarithms and applying \eqref{eq:symmetric}
proves \eqref{eq:conv}.

\Needspace{9\baselineskip}
\section{From a joint measurement to a sum over channel uses}\label{sec:blocks}

It remains to prove the lower bound in \eqref{eq:tail} for an
arbitrary sequence of unit vectors $\ket\psi\in\Sym^n\K$.
Copy $i$ consists of the systems $R_iB_iE_i$ for one channel use.
For product inputs, the log-likelihood ratio is a sum of outcomes
from individual copies. Can we still use such a sum when the copies
are entangled?

On the product of the marginal supports, \eqref{eq:L} gives
\begin{equation}\label{eq:add}
 L_{\rho\otimes\sigma}=L_\rho\otimes I+I\otimes L_\sigma .
\end{equation}
Measuring $L_\rho$ on each copy and adding the outcomes thus gives
the distribution of $L_{\rho^{\otimes n}}$ even when the measured
state is entangled across copies.
Our aim is therefore to change the observable while
keeping the measured state fixed. The next lemma, proved in
Appendix~\ref{app:spectral}, lets us do so with a threshold shift
of $\delta\sqrt n$ and a vanishing error in probability.

\begin{lemma}[Changing the observable while keeping the state fixed]\label{lem:compare}
Let $\tau,\rho,\sigma$ be sequences of states on $RBE$, where each
system may represent a block of copies. If
\[
        D(\tau\Vert\rho)+D(\tau\Vert\sigma)=o(\sqrt n),
\]
then for every fixed $\delta>0$, uniformly in $t$,
\begin{equation}\label{eq:three}
 \Pr_\tau\{L_\rho\le t\}
    \ge\Pr_\tau\{L_\sigma\le t-\delta\sqrt n\}-o(1).
\end{equation}
\end{lemma}

\subsection{Why divide the channel uses into two blocks?}

The most direct choice would be to replace $L_\psi$ by
$L_{\rho^{\otimes n}}$, where $\rho$ is the one-copy marginal of
$\psi$. The difficulty is that
\[
 D(\psi\Vert\rho^{\otimes n})=nH(\rho).
\]
For example, let $\ket 0,\ket 1$ be orthogonal unit vectors in $\K$
and take $\ket\psi=(\ket 0^{\otimes n}+\ket 1^{\otimes n})/\sqrt2$.
The relative entropy is $n$ bits for $n\ge2$. Yet measuring just
one copy in a basis containing $\ket 0$ and $\ket 1$ leaves all
remaining copies in a product state.

For general $\psi$, set $m\coloneqq\lfloor n^{2/3}\rfloor$. We take
$n$ large enough that $m\le n-m$. Measuring $m$ copies will bring the
expected entropy of each remaining copy down to $o(1/\sqrt n)$.
We cannot simply discard the measured block, since $mC(\N)$ can
exceed $\sqrt n$. We first separate the contributions of the two blocks.

Write $\psi^{(m)}$ and $\psi^{(n-m)}$ for their reduced states.
Each is supported on a symmetric subspace of polynomial dimension~\cite{Harrow}.
Since $\psi$ is pure,
\[
 D(\psi\Vert\psi^{(n-m)}\otimes\psi^{(m)})
   =2H(\psi^{(m)})\le 2\log\dim\Sym^m\K=O(\log n).
\]
By Lemma~\ref{lem:compare} and \eqref{eq:add}, for each fixed $\delta>0$,
\[
 \Pr_\psi\{L_\psi\le t\}
 \ge \Pr_\psi\{L_{\psi^{(n-m)}}+L_{\psi^{(m)}}\le t-\delta\sqrt n\}-o(1).
\]
The block observables commute. Set $t=nC(\N)+r\sqrt n$.
If the smaller block contributes at most $mC(\N)+\delta\sqrt n$,
it suffices that the larger block contribute at most
$(n-m)C(\N)+(r-2\delta)\sqrt n$. The union bound gives
\begin{align}
 &\Pr_\psi\{L_\psi\le nC(\N)+r\sqrt n\}\notag\\
 &\quad\ge \Pr_{\psi^{(n-m)}}\{L_{\psi^{(n-m)}}\le (n-m)C(\N)+(r-2\delta)\sqrt n\}
 \notag\\
 &\qquad -\Pr_{\psi^{(m)}}\{L_{\psi^{(m)}}>mC(\N)+\delta\sqrt n\}-o(1).
 \label{eq:split}
\end{align}
We need a sharp bound for the larger block. For the smaller block
it suffices to show that the subtracted probability tends to zero.

\subsection{Conditioning on the other block}

Fix $\ell\in\{m,n-m\}$. To bound the lower tail for a block of
$\ell$ copies, we measure the other $n-\ell$ copies. We do this
separately for each probability in \eqref{eq:split}, taking the
complement for the smaller block.

On those $n-\ell$ copies use the measurement for pure-state
estimation~\cite[Sec.~2.1]{Harrow},
\[
  \dim(\Sym^{n-\ell}\K)\,(\ket z\bra z)^{\otimes(n-\ell)}\,dz ,
\]
where $dz$ is the uniform probability measure on the unit sphere of $\K$.
The integral is the projection onto $\Sym^{n-\ell}\K$~\cite[Proposition~6]{Harrow},
so the measurement is complete on the
support of the measured block. Throughout, $\E_z$ averages over the
measurement outcomes, whose law is
\[
 \dim(\Sym^{n-\ell}\K)\,
 \Tr\!\left[\psi^{(n-\ell)}(\ket z\bra z)^{\otimes(n-\ell)}\right]dz .
\]
Since the measurement has rank one, the conditional state $\tau_z$
on $\Sym^\ell\K$ is pure almost surely. Write $\rho_z$ for its
one-copy marginal. Averaging gives $\E_z\tau_z=\psi^{(\ell)}$.

How well does $z$ predict one more copy? Test that copy with
$\ket z\bra z$. This inserts one more factor in the integral.
Since $\psi$ is symmetric, the projection onto the symmetric
subspace of $n-\ell+1$ copies fixes $\ket\psi$. Thus
\[
 \E_z\bra z\rho_z\ket z
 =\frac{\dim\Sym^{n-\ell}\K}{\dim\Sym^{n-\ell+1}\K}
 =\frac{n-\ell+1}{n-\ell+\dim\K}.
\]
Here we used $\dim\Sym^m\K=\binom{m+\dim\K-1}{m}$.
Measure $\rho_z$ in a basis containing $\ket z$.
Since $n-\ell\ge m$, the average probability of obtaining a different
basis vector is $O(1/m)$. The entropy of the outcome is at least
$H(\rho_z)$~\cite{Watrous}. It is at most the binary entropy of this
event plus its probability times $\log\dim\K$. By concavity of the
binary entropy,
\begin{equation}\label{eq:entropy}
 \E_z H(\rho_z)=O\!\left(\frac{\log m}{m}\right)=o(1/\sqrt n).
\end{equation}
Any $m\to\infty$ with $\sqrt n\,(\log m)/m\to0$ and $m/n\to0$ would work.

\subsection{One conditional state suffices for each threshold}

For $t=\ell C(\N)+s\sqrt n$, linearity in the measured state gives
\[
 \Pr_{\psi^{(\ell)}}\{L_{\psi^{(\ell)}}\le t\}
    =\E_z\Pr_{\tau_z}\{L_{\psi^{(\ell)}}\le t\}.
\]
We seek an outcome for which the conditional probability is at most
the average plus $o(1)$ and the conditional state allows us to apply
Lemma~\ref{lem:compare}. A lower bound on that one probability will
then give a lower bound on the average.

By purity of $\tau_z$ and $\E_z\tau_z=\psi^{(\ell)}$,
\[
 \E_z D(\tau_z\Vert\psi^{(\ell)})
 =-\Tr\psi^{(\ell)}\log\psi^{(\ell)}
 =H(\psi^{(\ell)})=O(\log n).
\]
By \eqref{eq:entropy}, the nonnegative quantity
$D(\tau_z\Vert\psi^{(\ell)})/\sqrt n+\sqrt n\,H(\rho_z)$
has vanishing mean. By Markov's inequality it is at most the
square root of its mean except on a set of probability $o(1)$.
Thus, outside this set,
\[
 D(\tau_z\Vert\psi^{(\ell)})=o(\sqrt n),\qquad
 \sqrt n\,H(\rho_z)=o(1).
\]
Since the conditional probabilities lie in $[0,1]$, restricting the
average to the remaining outcomes changes it by at most $o(1)$.
Choose one of these outcomes whose conditional probability is at
most the restricted average.

Write $\tau$ for the selected state and $\rho$ for its one-copy
marginal. Since $D(\tau\Vert\rho^{\otimes\ell})=\ell H(\rho)=o(\sqrt n)$,
we can change $L_{\psi^{(\ell)}}$ to $L_{\rho^{\otimes\ell}}$ in
the state $\tau$. Measure $L_\rho$ on each copy and subtract $C(\N)$
from the outcome on copy $i$ to obtain $X_i$. For every $\delta>0$,
Lemma~\ref{lem:compare} and \eqref{eq:add} give
\begin{equation}\label{eq:localsum}
 \Pr_{\psi^{(\ell)}}\{L_{\psi^{(\ell)}}\le\ell C(\N)+s\sqrt n\}
 \ge \Pr\!\left\{\frac{1}{\sqrt n}\sum_{i=1}^{\ell}X_i\le s-\delta\right\}-o(1).
\end{equation}
The selected state $\tau$ may depend on $s$, but we use the same
$\tau$ for every $\delta>0$.

\section{A Gaussian bound for sums of dependent outcomes}\label{sec:local}

We now study the sum in \eqref{eq:localsum}. The state $\tau$ of
the $\ell$ copies is pure and symmetric. Its one-copy marginal
$\rho$ satisfies $\sqrt n\,H(\rho)=o(1)$. On each copy we measure
$L_\rho$ and subtract $C(\N)$ to obtain $X_i$. By Section~\ref{sec:tail},
the first two moments of $X_i$ are continuous in $\rho$, and
$\E X_i^4$ is bounded uniformly in $n$ and $i$.

To bound a lower-tail probability we approximate the indicator of
a lower half-line by a smooth nonincreasing function $f$. We take
$f$ and its first three derivatives to be bounded. Let
$G_1,\ldots,G_\ell$ be independent centered Gaussian variables,
independent of the outcomes, with $\E G_i^2=\E X_i^2$.
When this moment is zero, take $G_i=0$. We will show that
\begin{equation}\label{eq:gaussian}
 \E f\!\left(\frac1{\sqrt n}\sum_{i=1}^{\ell}X_i\right)
 \ge \E f\!\left(\frac1{\sqrt n}\sum_{i=1}^{\ell}G_i\right)-o(1).
\end{equation}
To see why we match second moments, consider replacing one outcome
at a time. For independent outcomes, the quadratic terms in Taylor's
formula cancel in expectation. Here we only need their expectations
to differ by $o(1/n)$ at each step. The linear term carries a factor
$1/\sqrt n$, so the sign matters. Since $f$ is nonincreasing, a
negative conditional mean helps the lower bound.

\subsection{How the other outcomes affect one copy}\label{sec:moments}

\paragraph{The linear term.}
We realize each measurement of $L_\rho$ by measuring $R_i,B_i,E_i$
in fixed marginal eigenbases of $\rho$. We record all three indices
even when eigenvalues coincide. Each $X_i$ is a function of these
indices. Conditioning on all triples except the one for copy $i$
leaves copy $i$ in a pure state $\varphi_i$, since the projections
on the other copies have rank one.
Averaging gives $\E\varphi_i=\rho$. In particular,
$\supp\varphi_i\subseteq\supp\rho$ almost surely and
\begin{equation}\label{eq:conditional}
 \E D(\varphi_i\Vert\rho)
    =\E\Tr\varphi_i(-\log\rho)=H(\rho).
\end{equation}

The conditional mean of $X_i$ is $\E_{\varphi_i}L_\rho-C(\N)$.
Since $\supp\rho\subseteq\K$, the pure state $\varphi_i$ comes from
a channel input. Thus $\E_{\varphi_i}L_{\varphi_i}\le C(\N)$
by \eqref{eq:pur}. To compare the two means, observe that for every
pure state $\varphi$ supported on $\supp\rho$,
\begin{align}
 \E_\varphi L_\rho-\E_\varphi L_\varphi
 &=D(\varphi_R\Vert\rho_R)+D(\varphi_B\Vert\rho_B)
       -D(\varphi_E\Vert\rho_E)\nonumber\\
 &\le 2D(\varphi\Vert\rho).
 \label{eq:shift}
\end{align}
The identity follows by expanding the three relative entropies.
Data processing~\cite{Lindblad} bounds each positive term by
$D(\varphi\Vert\rho)$. With $x_+=\max\{x,0\}$, averaging over
$\varphi_i$ and using~\eqref{eq:conditional} gives
\begin{equation}\label{eq:means}
 \E\!\left[\big(\E[X_i\mid\text{indices on all other copies}]\big)_+\right]
 \le 2H(\rho)=o(1/\sqrt n).
\end{equation}

\paragraph{The quadratic term.}
Let $p$ be the joint law of all the eigenbasis indices.
Form $q$ by drawing the three indices on copy $i$ afresh from
their joint marginal, independently of the other copies.
Given the other indices, the conditional laws on copy $i$ under
$p$ and $q$ come from measuring $\varphi_i$ and $\rho$, respectively.
By the chain rule, data processing, and \eqref{eq:conditional},
\[
 D(p\Vert q)\le \E D(\varphi_i\Vert\rho)=H(\rho).
\]
Thus $\|p-q\|_1=o(1)$ uniformly in $i$ by Pinsker's
inequality~\cite[Theorem~5.38]{Watrous}. For any real function $h$ of the
outcomes, Cauchy--Schwarz gives
\begin{equation}\label{eq:moments}
 |\E_p h-\E_q h|
 \le \sqrt{\|p-q\|_1\,(\E_p h^2+\E_q h^2)} .
\end{equation}
In particular, the change in expectation is $o(1)$ for $X_i^2$
times any uniformly bounded function of the other outcomes, and
for $X_iX_j$ with $i\ne j$. Indeed, $p$ and $q$ have the same
one-copy marginals, so the fourth moment bound and Cauchy--Schwarz
give a uniform bound on both second moments in \eqref{eq:moments}.

\subsection{Replacing one outcome at a time}\label{sec:replacement}

We adapt Chatterjee's Lindeberg argument for dependent
variables~\cite[Theorem~1.1]{Chatterjee}. Since $f'\le0$, it suffices to control
the positive part of the conditional mean. Replace $X_\ell,\ldots,X_1$
in that order by their Gaussian counterparts. At step $i$ the other
terms contribute
\[
 W_i\coloneqq\frac{X_1+\cdots+X_{i-1}+G_{i+1}+\cdots+G_\ell}{\sqrt n}.
\]
Taylor expansion about $W_i$ gives
\begin{align*}
 &\E\big[f(W_i+X_i/\sqrt n)-f(W_i+G_i/\sqrt n)\big]\\
 &\qquad=\frac1{\sqrt n}\E[f'(W_i)X_i]
     +\frac1{2n}\E\big[f''(W_i)(X_i^2-\E X_i^2)\big]
     +O(n^{-3/2}).
\end{align*}
Here $G_i$ is centered, independent of $W_i$, and matches the
second moment of $X_i$. The fourth moment bound for $X_i$ thus
controls the third absolute moments of both variables uniformly.

Condition on the indices of all other copies and on the Gaussian
variables in $W_i$. Independence of the Gaussians leaves the
conditional mean in \eqref{eq:means} unchanged. Since $f'\le0$,
\[
 \frac1{\sqrt n}\E[f'(W_i)X_i]\ge
 -\frac{2\|f'\|_\infty}{\sqrt n}H(\rho).
\]
For the quadratic term, fix the Gaussian variables in $W_i$. Under
$q$, $X_i$ is independent of $W_i$ and has its original distribution.
Thus the expectation of $f''(W_i)(X_i^2-\E X_i^2)$ vanishes. By
\eqref{eq:moments} the corresponding expectation under $p$ is $o(1)$
uniformly in $i$ and the fixed Gaussian values. Thus the quadratic
term is $o(1/n)$.
The sum of the linear terms is bounded below by
$-2\|f'\|_\infty\sqrt n\,H(\rho)$, which tends to zero.
Summing the Taylor expansions over the $\ell\le n$ steps gives
\eqref{eq:gaussian} by cancellation of consecutive expectations.

\subsection{What each block contributes}

Fix $s\ne0$ and $0<2\delta<|s|$. Choose a smooth nonincreasing $f$
satisfying
$\mathbf 1_{\{x\le s-2\delta\}}\le f(x)\le\mathbf 1_{\{x\le s-\delta\}}$.
Combining \eqref{eq:localsum} and \eqref{eq:gaussian} gives
\begin{equation}\label{eq:large}
 \Pr_{\psi^{(\ell)}}\{L_{\psi^{(\ell)}}\le\ell C(\N)+s\sqrt n\}
 \ge \Pr\!\left\{\frac1{\sqrt n}\sum_{i=1}^\ell G_i\le s-2\delta\right\}-o(1).
\end{equation}
By symmetry, the Gaussian sum on the right has variance
$(\ell/n)\E X_1^2$.

\paragraph{The smaller block.}
When $\ell=m$, this variance tends to zero because $m/n\to0$
and $\E X_1^2$ is uniformly bounded. Thus for every $s>0$,
\[
 \Pr_{\psi^{(m)}}\{L_{\psi^{(m)}}>mC(\N)+s\sqrt n\}\longrightarrow0 .
\]

\paragraph{The larger block.}
When $\ell=n-m$, take a subsequence along which the probability on
the left of \eqref{eq:large} approaches its lower limit.
Since $\K$ is finite dimensional, pass to a further subsequence
along which $\rho$ converges. The limit is pure because $H(\rho)\to0$.
For the corresponding input $\theta$ in \eqref{eq:pure}, continuity
of the first two moments gives
\[
 \E X_1\longrightarrow I(\theta;\N)-C(\N),\qquad
 \Var X_1\longrightarrow V(\theta;\N).
\]
If $I(\theta;\N)<C(\N)$, the original sum in \eqref{eq:localsum}
already gives the required bound. Indeed, applying \eqref{eq:moments}
to $X_iX_j$ gives $\operatorname{Cov}(X_i,X_j)=o(1)$ uniformly
in $i\ne j$, since $X_i$ and $X_j$ are independent under $q$.
By symmetry, the variance of the sample average is
\[
 \Var\!\left(\frac1\ell\sum_{i=1}^\ell X_i\right)
 =\frac{\Var X_1}{\ell}
 +\frac{\ell-1}{\ell}\operatorname{Cov}(X_1,X_2)\longrightarrow0.
\]
The mean tends to a strictly negative value, whereas the threshold
$(s-\delta)\sqrt n/\ell$ tends to zero. Chebyshev's inequality now
shows that the probability on the right of \eqref{eq:localsum}
tends to one.

\begingroup
\subsection{From the two blocks to the second-order formulas}

\begin{proof}[Completion of the proof of Theorem~\ref{thm:tail}]
It remains to consider a capacity-achieving limiting input $\theta$
for the larger block. Now $\E X_1\to0$, so the variance of the
Gaussian sum in \eqref{eq:large} satisfies
\[
 \frac{n-m}{n}\E X_1^2
  =\frac{n-m}{n}\big(\Var X_1+(\E X_1)^2\big)
  \longrightarrow V(\theta;\N).
\]
The lower limit on the left of \eqref{eq:large} is therefore at least
$\Phi((s-2\delta)/\sqrt{V(\theta;\N)})$. This also holds at zero
variance because $s-2\delta\ne0$.

The subsequence was chosen independently of $\delta$.
Letting $\delta\downarrow0$ and then minimizing over capacity-achieving
inputs gives a bound that also holds in the preceding case, where
the probability tends to one. Thus for every $s\ne0$,
\[
 \liminf_{n\to\infty}
 \Pr_{\psi^{(n-m)}}\{L_{\psi^{(n-m)}}\le(n-m)C(\N)+s\sqrt n\}
 \ge \min_{\theta:I(\theta;\N)=C(\N)}
              \Phi\!\left(\frac s{\sqrt{V(\theta;\N)}}\right).
\]
The minimum uses the smallest variance for $s<0$ and the largest
for $s>0$, so it is continuous away from zero. For $0<2\delta<|r|$,
apply this bound at $s=r-2\delta$ and the smaller block bound at
$s=\delta$ in \eqref{eq:split}. Letting $\delta\downarrow0$ gives the claimed lower
bound for every sequence of symmetric purifications, including
those whose probabilities are within $1/n$ of the infimum in
\eqref{eq:tail}. Product inputs give the reverse bound.
\end{proof}

\Needspace{19\baselineskip}
\begin{proof}[Proof of Theorem~\ref{thm:main}]
By Section~\ref{sec:transfer} it suffices to prove \eqref{eq:infoexp}.
Since $\Phi^{-1}(\epsilon)$ changes sign at $1/2$, \eqref{eq:dispersion} gives
\[
 \sqrt{V_\epsilon(\N)}\,\Phi^{-1}(\epsilon)
 =\max_{\theta:\,I(\theta;\N)=C(\N)}\sqrt{V(\theta;\N)}\,\Phi^{-1}(\epsilon).
\]
Choose nonzero $r_-$ and $r_+$ strictly below and above this value,
respectively. At $r_-$ a maximizing input makes the corresponding term
in \eqref{eq:tail} strictly less than $\epsilon$. At $r_+$ every
capacity-achieving input gives a value strictly greater than $\epsilon$,
so the attained minimum also exceeds $\epsilon$. The convention in
Theorem~\ref{thm:tail} covers zero variance in both cases.

Choose $\delta>0$ smaller than both gaps. For all large $n$,
the infimum in \eqref{eq:tail} is below $\epsilon-\delta$ at $r_-$
and above $\epsilon+\delta$ at $r_+$. Thus some input satisfies
the premise of \eqref{eq:ach} and every symmetric purification
satisfies that of \eqref{eq:conv}. Combining these bounds with
\eqref{eq:order} yields
\begin{align*}
 nC(\N)+\sqrt n\,r_- -2-\log(1/\delta)
 &\le \log M^\star_{\EA}(\N^{\otimes n},\epsilon)\\
 &\le I_{\mathrm{H}}^{\epsilon}(\N^{\otimes n})
 \le nC(\N)+\sqrt n\,r_+ +2\log(2/\delta).
\end{align*}
Subtract $nC(\N)$, divide by $\sqrt n$, and let $n\to\infty$.
Letting $r_-$ and $r_+$ approach
$\sqrt{V_\epsilon(\N)}\,\Phi^{-1}(\epsilon)$ proves \eqref{eq:infoexp}.
This also handles a zero coefficient, since we approach zero from
both sides.
\end{proof}

\bigskip
\small
\noindent\textbf{Acknowledgments.}
OpenAI's ChatGPT assisted in developing the arguments and drafting
this paper. M.B. acknowledges support from the European Research
Council (ERC Grant Agreement No.~948139) and the Cluster of Excellence
Matter and Light for Quantum Computing (ML4Q-2). M.B. also received
a grant of access to OpenAI models through the ChatGPT for Academic
Researchers program.

\medskip
\noindent\textbf{Note.}
We first derived these results on September~9, 2026, with the assistance
of \mbox{ChatGPT-6 Astra}. Our original proof relied on Schur--Weyl
duality. We subsequently simplified it with the help of
\mbox{ChatGPT-6.3 Astra}.

\medskip
\noindent
In concurrent and independent work, Kun Fang and Zhiwei Song~\cite{FS}
also derived the coding formula~\eqref{eq:main} for both assistance
models and the expansion~\eqref{eq:infoexp} of the Matthews--Wehner
bound. Our converse proof differs substantially from theirs. Fang and Song
use a product vector to bound the spectral tail of an observable
common to all symmetric inputs. We condition on a measurement
outcome for one block of channel uses and apply a Lindeberg
argument~\cite{Chatterjee} to a sum of correlated outcomes on the other.
\par
\endgroup

\clearpage
\appendix

\section{How tail probabilities change with the observable}\label{app:spectral}

\begin{proof}[Proof of Lemma~\ref{lem:compare}]
\begin{samepage}
With the state $\tau$ fixed, we bound the probability that $L_\rho$
exceeds $t$ in terms of the probability that $L_\sigma$ exceeds
$t-3u$. The error depends on the relative entropies of $\tau$ with
respect to $\rho$ and $\sigma$. For every~$u>2$,
\begin{equation}\label{eq:quantcmp}
 \sqrt{\Pr_\tau\{L_\rho>t\}}\le
 \sqrt{\Pr_\tau\{L_\sigma>t-3u\}}+
 \sqrt{\frac{2D(\tau\Vert\rho)+D(\tau\Vert\sigma)+3}{u-2}} .
\end{equation}
Since the observables need not commute, we compare their spectral
projections. Each of the three logarithms in \eqref{eq:L} contributes
$u$ to the threshold shift. We may assume both relative entropies
are finite.
\end{samepage}

Apply Lemma~\ref{lem:projection} to each pair of marginals in the
order shown below, and denote the resulting projection by $W_X$.
Let $a_X,b_X$ denote the eigenvalues of $\rho_X,\sigma_X$.
A nonzero matrix element of $I_X-W_X$ between the corresponding
eigenvectors requires the condition in the last column.
\[
\begin{array}{c@{\qquad}c@{\qquad}c@{\qquad}c}
  \text{system}&\text{first state}&\text{second state}&\text{condition}\\ \hline
  E&\rho_E&\sigma_E&a_E\le 2^u b_E\\
  R&\sigma_R&\rho_R&b_R\le 2^u a_R\\
  B&\sigma_B&\rho_B&b_B\le 2^u a_B
\end{array}
\]
We reverse the order on $R$ and $B$ because their eigenvalues appear
in the denominator. For positive marginal eigenvalues, a nonzero
matrix element of
$G\coloneqq(I_R-W_R)\otimes(I_B-W_B)\otimes(I_E-W_E)$ between the
corresponding product eigenvectors therefore requires
\[
 \frac{a_E}{a_Ra_B}\le 2^{3u}\frac{b_E}{b_Rb_B}.
\]
Thus the matrix element vanishes if the first ratio is above $2^t$ and the
second is at most $2^{t-3u}$.

Let $P\coloneqq\proj{L_\rho>t}$ and $Q\coloneqq\proj{L_\sigma>t-3u}$.
The preceding observation gives
\[
                     PG(I-Q)\sqrt{\tau}=0 .
\]
Indeed, finiteness of the relative entropies implies
$\supp\tau\subseteq\supp\rho\cap\supp\sigma$.
Thus $\sqrt\tau$ has range in the product of the marginal supports
of $\sigma$. On this subspace $I-Q$ projects onto $L_\sigma\le t-3u$,
while $P$ projects onto $L_\rho>t$ within the product of the
marginal supports of $\rho$. We can now insert $Q$ without commuting it
past $P$ or $G$. In the Hilbert--Schmidt norm,
\begin{align*}
 \sqrt{\Pr_\tau\{L_\rho>t\}}
 &=\|P\sqrt\tau\|_2
 =\|PGQ\sqrt\tau+P(I-G)\sqrt\tau\|_2\\
 &\le\sqrt{\Pr_\tau\{L_\sigma>t-3u\}}+\sqrt{\Tr\tau(I-G)} .
\end{align*}

It remains to bound the last term. Lemma~\ref{lem:projection} gives
$\Tr\sigma_E W_E\le 2^{2-u}$. Applying data processing~\cite{Lindblad}
to the measurement $\{W_E,I_E-W_E\}$ and bounding the binary entropy
by one bit yields
\[
   D(\tau\Vert\sigma)
       \ge (u-2)\Tr\tau_E W_E-1 .
\]
For $R$ and $B$ the same argument uses $D(\tau\Vert\rho)$.
Since the three projections act on distinct systems,
\[
 \Tr\tau(I-G)\le\sum_{X=R,B,E}\Tr\tau_X W_X
 \le \frac{2D(\tau\Vert\rho)+D(\tau\Vert\sigma)+3}{u-2}.
\]
In \eqref{eq:quantcmp} take $u=\delta\sqrt n/3$. The error is
$o(1)$ uniformly in $t$. Using $a-b\le2(\sqrt a-\sqrt b)_+$ for
$a,b\in[0,1]$ and taking complements gives \eqref{eq:three}.
\end{proof}

\clearpage
\pdfbookmark[1]{References}{references}

\end{document}